\documentclass[a4paper, 10 pt, conference]{ieeeconf}

\IEEEoverridecommandlockouts

\usepackage{listings}
\usepackage{xcolor}
\usepackage{balance}

\lstdefinelanguage{OCL}{
    morekeywords={context, inv, pre, post, self, result, if, then, else, endif, and, or, not, implies, exists, forAll, iterate, select, reject, collect, size, isEmpty, notEmpty},
    sensitive=true,
    morecomment=[l]{--},
    morestring=[b]",
}

\newcommand{\greenBox}[1]{#1}
\usepackage{xspace}

\definecolor{se-green}{RGB}{0,128,0}
\definecolor{se-blue} {RGB}{0,0,204}

\newcommand{\grPct}[1]{(\greenBox{#1}\%)\xspace}

\newcommand{\grPctN}[1]{\greenBox{#1}\%\xspace}

\newcommand{\rdNum}[1]{\greenBox{#1}}
\newcommand{\pctNum}[1]{\grPct{#1}}
\newcommand{\pctNoBrackets}[1]{\grPctN{#1}}

\newcommand{\lazyNumSubj}[2]{\rdNum{#1} (\pctNoBrackets{#2})\xspace}

\usepackage[utf8]{inputenc}
\usepackage{graphicx}     \usepackage{amsmath}

\usepackage{eurosym}
\usepackage{paralist}
\usepackage{mdframed}
\usepackage{blindtext}
\usepackage{soul}
\usepackage{comment}
\usepackage[TS1,T1]{fontenc}

\let\labelindent\relax
\usepackage{enumitem}

\usepackage{enumitem}
\usepackage{multirow}
\usepackage[labelfont=bf]{caption}

\usepackage[most]{tcolorbox}

\usepackage{array}
\usepackage{longtable}
\usepackage{booktabs}
\usepackage{tabularx}

\newcolumntype{L}[1]{>{\raggedright\let\newline\\\arraybackslash\hspace{0pt}}m{#1}}
\newcolumntype{C}[1]{>{\centering\let\newline\\\arraybackslash\hspace{0pt}}m{#1}}
\newcolumntype{R}[1]{>{\raggedleft\let\newline\\\arraybackslash\hspace{0pt}}m{#1}}

\usepackage{enumitem}

\usepackage{threeparttable}

\usepackage{url}

\usepackage[bookmarksopen,
    colorlinks,
    linkcolor=black,
    urlcolor=black,
    citecolor=black,
    breaklinks,
    linktocpage=true]{hyperref}
\AtBeginDocument{

}

\usepackage{xurl}

\usepackage[nomain,acronym,hyperfirst=false]{glossaries}
\usepackage{xspace}
\glsdisablehyper
\setacronymstyle{long-short}
\glsenableentrycount

\newcommand{\singular}[1]{\cgls{#1}\xspace}
    \newcommand{\plural}[1]{\cglspl{#1}\xspace}

\xspaceaddexceptions{/ -}                      \newcommand{\abkuerzung}[2]{\newacronym{#1}{#1}{#2}}

\abkuerzung{AAS}{asset administration shell}
\newcommand{\aas}{\singular{AAS}}

\abkuerzung{BT}{behavior tree}
\newcommand{\bt}{\singular{BT}}

\newcommand{\bts}{\plural{BT}}

\abkuerzung{CSS}{Capability-Skill-Service}
\newcommand{\CSS}{\singular{CSS}}

\abkuerzung{LTL}{Linear Temporal Logic}
\newcommand{\ltl}{\singular{LTL}}

\abkuerzung{OCL}{Object Constraint Language}
\newcommand{\ocl}{\singular{OCL}}

\abkuerzung{OPC UA}{Open Platform Communications Unified Architecture}
\newcommand{\opcua}{\singular{OPC UA}}

\abkuerzung{OWL}{Web Ontology Language}
\newcommand{\OWL}{\singular{OWL}}

\abkuerzung{PLC}{Programmable Logic Controller}
\newcommand{\plc}{\singular{PLC}}

\abkuerzung{PPR}{Product Process Resource}
\newcommand{\ppr}{\singular{PPR}}

\abkuerzung{ROS 2}{Robot Operating System 2}
\newcommand{\rostwo}{\singular{ROS 2}}

\abkuerzung{ROS}{Robot Operating System}
\newcommand{\ROS}{\singular{ROS}}

\abkuerzung{SMS}{systematic mapping study}
\newcommand{\sms}{\singular{SMS}}

\abkuerzung{UML}{Unified Modeling Language}
\newcommand{\uml}{\singular{UML}}

\usepackage{xspace}
\usepackage{ifdraft}

\newcommand*{\eg}{\textit{e.g.,}\@\xspace}



\definecolor{se-green}{RGB}{0,128,0}
\definecolor{se-blue} {RGB}{0,0,204}

\newcounter{requirement}[section]

\usepackage{ifdraft}
\usepackage{ifthen}

\usepackage[disable]{todonotes}
  \hypersetup{hidelinks}

\DeclareUnicodeCharacter{301}{XXXXXXXXXXX}
\DeclareUnicodeCharacter{302}{XXXXXXXXXXX}
\DeclareUnicodeCharacter{308}{XXXXXXXXXXX}

\usepackage{listings}
\usepackage{color}

\hypersetup{draft}
\begin{document}

\title{A Unifying Metamodel for Skill-Based Manufacturing}

\author{
    \authorblockN{Alexander Uhl\authorrefmark{1}, Jérôme Pfeiffer\authorrefmark{1}, Carsten Ellwein\authorrefmark{1}, Patrick Fischer\authorrefmark{2},\\ Andrey Morozov\authorrefmark{2}, Max Hossfeld\authorrefmark{3}, and Andreas Wortmann\authorrefmark{1}}
    \authorblockA{\authorrefmark{1}
        \textit{Institute for Control Engineering of Machine Tools and Manufacturing Units (ISW)} \\
        \textit{University of Stuttgart}, Stuttgart, Germany \\
        \{alexander.uhl, jerome.pfeiffer, carsten.ellwein, andreas.wortmann\}@isw.uni-stuttgart.de}
    \authorblockA{\authorrefmark{2}
        \textit{Institute of Industrial Automation and Software Engineering (IAS)} \\
        \textit{University of Stuttgart}, Stuttgart, Germany \\
        patrick.fischer.research@proton.me, andrey.morozov@ias.uni-stuttgart.de}
    \authorblockA{\authorrefmark{3}
    \textit{InnovationsCampus Future Mobility (ICM)}\\
    \textit{University of Stuttgart}, Stuttgart, Germany \\
max.hossfeld@icm.uni-stuttgart.de}
}

 \maketitle
\begin{abstract}
Skill-based manufacturing is a paradigm that decouples production planning and execution by modeling both the capabilities required for production and the specific skills provided by resources. 
The central challenge in this field is to establish a clear, common cross-domain definition of what constitutes a ``skill'' to facilitate broader adoption of this paradigm.
Previous research has yielded numerous skill metamodels, but because they are heavily specialized to distinct applications, such as robot programming or production optimization, they fail to provide a common, cross-domain understanding. 
To resolve this fragmentation, we extracted and synthesized the essential elements of existing frameworks into a single, unifying metamodel. 
We executed a systematic mapping study to identify 33 distinct skill metamodels, thoroughly analyzed their structural features, and used these insights to engineer our unified model. 
Ultimately, this common framework enables researchers and practitioners to readily select appropriate modeling features across diverse manufacturing applications without repeatedly reinventing foundational concepts.
\end{abstract}

\section{Introduction}
\label{sec:Introduction}
The modern manufacturing landscape is undergoing a fundamental transformation, driven by the increasing demand for high product variety and shortened product lifecycles. 
To remain competitive, manufacturing systems must transition from rigid, high-volume production lines to highly flexible and reconfigurable environments capable of mass customization~\cite{ellwein2018production}. 
In traditional automation, the process logic is often hard-coded into specific machine controllers, such that even minor changes to the product design or resource hardware can require extensive manual reprogramming~\cite{machines12020142}.

Skill-based manufacturing, in contrast, aims at describing abstract production capabilities and machine skills (\eg screwing, drilling, transporting) independently of a specific resource \cite{P6}.
This enables a dynamic matchmaking in which product requirements are mapped against available skills. 
The effectiveness of this paradigm depends on how skills are understood and modeled~\cite{froschauer2022survey} and we identified at least two modeling paradigms in skill-based manufacturing:  
In manufacturing, the Product-Process-Resource (PPR) framework uses skills to improve product manufacturability by enabling process generalization and automated product-resource matching \cite{P535, P19}. 
In contrast, in robotics, skills simplify complex programming workflows \cite{P8, P546, 6630615}. 
Here, they are typically integrated directly into planning or sequencing layers, often structured through task hierarchies.
Despite its potential, the adoption of skill-based manufacturing is currently hampered by significant research fragmentation~\cite{froschauer2022survey}, which can be illustrated by the numerous skill metamodels available in the literature.\\
These metamodels are often specialized to distinct sub-domains, such as robot programming or production optimization, and employ different concepts (\eg pre- and postconditions, hierarchical mechanisms, or encapsulate state machines) tailored to their application domain.
Yet both benefits rely on a uniform skill-description. Product and resource matching fails when machine tool and robot skills expose incompatible interfaces and conditions and planning algorithms cannot sequence skills whose behavior is described in different formalisms.
Thus, foundational concepts are repeatedly reinvented for each new application.\\
To resolve this fragmentation, we present two contributions:
(1) A comparison of 33 distinct skill metamodels resulting from a \sms. 
These metamodels are analyzed for their structural features to extract the essential elements.
(2) A metamodel of unifying skills that harmonizes these diverse approaches.
This common framework enables practitioners to easily select the appropriate modeling features in diverse manufacturing applications, fostering a wider adoption of the skill-based paradigm in the industry.
Unlike prior metamodels, our contribution does not introduce another domain-specific skill model; rather, it presents a synthesis model systematically derived from recurring constructs identified across 33 existing metamodels. The proposed unified metamodel combines core concepts from the core skill model to enable instantiation across different domains. By ensuring that skills are commonly defined, they remain interchangeable across fields such as machine tools and robotics.
 \section{State of the Art of Skill Metamodels}
Existing skill metamodels can be broadly grouped into robotics-oriented models \cite{P8, P546, 6630615}, manufacturing and \ppr  oriented models \cite{P535, P19}, \opcua/\aas oriented execution models \cite{P606, P616, P617}, and formal ontology description models \cite{P535}. Robotics-oriented approaches emphasize reusable behaviors and task execution, often using \bts or extended behavior trees. Manufacturing-oriented approaches focus on \ppr matching, capability descriptions, and production planning. \opcua/\aas-oriented models emphasize interoperability and execution interfaces. 

The \CSS model \cite{P535} differentiates between the terms capability, skill and service. They define capability as \emph{"an implementation-independent specification of a function in industrial production to achieve an effect in the physical or virtual world”} and a skill as \emph{"an executable implementation of an encapsulated (automation) function specified by a capability"}. Since this differentiation is not made by all authors on skill metamodels we categorize the metamodels by considering technology-agnosticity, independent of the wording \emph{"capability"} or \emph{"skill"}.

However, these lines of work remain partially disconnected: some models define interfaces but not behavior, others define behavior but remain technology-specific, and only a minority provide explicit support for constraints. This motivates a unifying metamodel that integrates the recurring concepts across existing approaches while remaining technology-agnostic.

\section{Research Method}
\label{sec:research_method}

To identify relevant skill metamodels for our unifying metamodel, we proceeded as follows:
\begin{inparaenum}[(1)]
\item First, we decided on the scope of searching for metamodels or modeling techniques on the topic of "skill-" or "capability-based" manufacturing. 
\item Based on this scope, we determined our search query and carried out an \sms \cite{petersen2015guidelines}. 
\item Based on our inclusion and exclusion criteria, we then removed publications that are not relevant in a screening phase. 
\item Afterward, we analyzed the publications in detail, removed papers that do not describe a metamodel, and otherwise clustered the concepts of the metamodels comprised in relevant papers. 
\item From this clustering, we finally derived the unifying metamodel for skill-based manufacturing. 
\end{inparaenum}

\subsection{Search Strategy and Data Sources}
We queried the literature databases of IEEE, Springer, Scopus, and ACM with the following search term: 
\begin{mdframed}[nobreak=true]
\texttt{("skill-based" OR "capability-based") AND ("model" OR "modeling" OR "representation" OR "architecture" OR "metamodel" OR "modeling language" OR "software language") AND ("manufacturing" OR "production")}
\end{mdframed}
We excluded Google Scholar due to its limitations in indexing consistency and difficulty in performing standardized, replicable searches \cite{boeker2013google}. 
Instead, we employed snowballing \cite{wohlin2014guidelines} to identify potentially relevant literature that we might have missed in the initial search. 
Our search produced a corpus of $531$ potentially relevant publications, which is available via the replication package of this study\footnote{\label{fn:replication} \nolinkurl{https://doi.org/10.5281/zenodo.21824259}.}.

\subsection{Screening Papers for Inclusion and Exclusion}
We applied the following inclusion and exclusion criteria
to keywords, titles, and abstracts of the unique $531$ publications, resulting in $87$ relevant papers:\\
\textbf{Inclusion criteria:}
\begin{inparaenum}[(1)]
  \item Publications in peer-reviewed sources, such as journals, conferences, and workshops. Peer-reviewed publications, especially workshops, are identified by evaluating the reputation of the digital library hosting the publication, the rigor of the submission requirements in the Call for Papers, and the expertise of the listed Program Committee.
  \item Publications accessible electronically.
  \item Publications available in English.
  \item Publications from which we could deduce, from the title, abstract, or keywords, that the publication is about skill-based or capability-based manufacturing.
\end{inparaenum}\\
\textbf{Exclusion criteria:}
\begin{inparaenum}[(1)]
  \item Publications from sources without systematic peer review processes, such as books, magazines, and websites. Publications were excluded if they lacked a rigorous peer-review process, e.g., if the submission focus was on 'participation' rather than 'quality evaluation,' if the venue was a self-published repository, or if the reviewers were not listed or lacked established credentials in the field.
  \item Short papers of less than four pages (excluding references), such as editorials and reviews.
  \item Edited volumes and monographs.
  \item Studies presenting literature reviews or mapping studies. \item Publications, where the term ``skill'' refers to human skill in the sense of manual labor or ``workers''.
\end{inparaenum}
Among the relevant publications, $33$ works described a skill metamodel. These metamodels are used to identify and cluster common classes. Within each cluster, the metamodels are compared and serve as the basis for unification and extension.

\subsection{Clustering metamodel concepts}
To cluster the classes that comprise each of the $33$ metamodels, we apply the following process.
\begin{enumerate}
    \item Identify the skill metamodel in the publication. If the skill model is part of a larger system description, determine the boundaries of the skill model within the system.
    \item Identify each class in the boundaries of the skill metamodel. Depending on the metamodel, this can be a class (\uml), a concept (ontology), or a name for a concept (informal description).
    \item Try matching the class syntactically and semantically with an existing cluster of previously extracted classes. If no matching cluster exists, create a new cluster and add the extracted class to it.
    \item If possible, identify the input and output associations and the cardinality of the clustered class.
\end{enumerate}

Describing the identification and clustering of all model elements of the selected $33$ metamodels would exceed the scope of this paper. The full clustering table is available as part of the replication package.

\subsection{Metamodel Unification and Synthesis}
\label{subsec:metamodel_unification}
 Clusters based on the literature review are harmonized into a single domain-neutral metamodel. 
The metamodel elements forming the largest clusters become the main elements of the unifying metamodel. These elements of a skill are property, behavior, constraint, and a skill interface consisting of parameter, status, and result. 
Besides, this involves abstracting specialized features into generalized types and resolving structural inconsistencies. 
Because the literature presents varying levels of granularity or underspecified elements, we enable type extension.  
Thereby, outlier elements are abstracted into generalized types, \eg energy data \cite{P101} and completion protocols \cite{P537} were synthesized into a generic \textit{result} type. 
Furthermore, redundant composite concepts (such as \textit{skill templates} \cite{P8} or \textit{parallel skills} \cite{P550}) and highly specialized mechanisms, \eg \textit{recovery protocols} \cite{P19}) are omitted to prioritize a streamlined, foundational framework.

 \section{Clustering of Skill Metamodels}
\label{sec:findings}

Based on a corpus of $33$ papers describing skill metamodels, we identified clusters of metamodel concepts. 
Based on these clusters, we compare the metamodels to ultimately derive a unifying metamodel for skill-based manufacturing. 

\subsection{Identified Clusters}
\label{sec:identifiedclusters}
For the comparison of the skill metamodels, we derived four different clusters of concepts with different characteristics that are described in the following:\\
\textbf{Skill Interface} Evaluates what features the interface of a skill comprises.
\begin{itemize}
    \item \emph{Parameter (P):} Indicates whether the skill can accept input parameters to configure its execution. 
    \item \emph{Result (R):} Defines if a mechanism exists to return data or variables upon the skill's completion.
    \item \emph{Status (S):} Indicates whether the skill interface exposes its current execution status (e.g., Idle, Running, Suspended).
    \item \emph{No Information (-)}: None of the above information is explicitly specified or otherwise available.
\end{itemize}

\noindent
\textbf{Behavior:} Describes how the skill metamodel implements the internal control flow and execution behavior of the skill.
\begin{itemize}
    \item \emph{State Machine (SM):} The skill is modeled as a set of discrete states and transitions, traditional in \plc  programming.
    \item \emph{Behavior Tree (BT):} A hierarchical, tree-structured model used in robotics for modular and interruptible tasks.
    \item \emph{Activity Diagram (AD):} Based on \uml, representing behavior as a workflow of stepwise activities.
    \item \emph{Business Process Model and Notation (BPMN):} Modeling behavior as business-level sequences.
    \item \emph{No Information (-)}: None of the above information is explicitly specified or otherwise available.
\end{itemize}

\noindent
\textbf{Technology-Agnostic:} Evaluates whether the metamodel is independent of specific implementation technologies.
\begin{itemize}
    \item \emph{Agnostic ($\bullet$):} Platform-independent and conceptual (not tied to specific middleware like \opcua or \ROS).
    \item \emph{Not Agnostic ($\circ$):} Coupled to a specific technology stack or protocol.
\end{itemize}

\noindent
\textbf{Constraints:} Assesses whether the metamodel includes formal mechanisms to define execution conditions.
\begin{itemize}
    \item \emph{Fulfilled ($\bullet$):} Explicitly supports constraints, such as preconditions, postconditions, or safety rules.
    \item \emph{Not fulfilled ($\circ$):} Lacks a structured way to define these execution rules internally.
\end{itemize}

\subsection{Comparison of Metamodels}
\begin{table}[htbp]
\begin{minipage}{\linewidth}
    \centering
    \renewcommand{\arraystretch}{1.0}
    \caption{Comparison of skill metamodels identified in the literature.}
    \label{tab:metamodel_comparison}
    \begin{tabular}{p{0.1\linewidth} p{0.15\linewidth} p{0.15\linewidth} p{0.18\linewidth} p{0.18\linewidth}}
        \toprule
        \textbf{Paper} & 
        \textbf{\shortstack[l]{Skill \\ Interface}} & 
        \textbf{Behavior} & 
        \textbf{\shortstack[l]{Technology \\ Agnostic}} & 
        \textbf{Constraints} \\
        \midrule
        \cite{P535} & P, R, S & SM & $\bullet$ & $\bullet$ \\
        \cite{P19} & R, S & SM & $\circ$ & $\bullet$ \\
        \cite{P8} & P & - & $\circ$ & $\circ$ \\
        \cite{P546} & P, S & - & $\bullet$ & $\circ$ \\
        \cite{P606} & P, R, S & SM & $\circ$ & $\circ$ \\
        \cite{P616} & P, R, S & - & $\circ$ & $\circ$ \\
        \cite{P617} & P, S & - & $\circ$ & $\circ$ \\
        \cite{P101} & S & - & $\circ$ & $\circ$ \\
        \cite{P537} & P & AD & $\bullet$ & $\bullet$ \\
        \cite{P3} & P, S & BT & $\circ$ & $\bullet$ \\
        \cite{P550} & P & - & $\bullet$ & $\bullet$ \\
        \cite{P5} & P & SM & $\bullet$ & $\circ$ \\
        \cite{P9} & - & BPMN & $\bullet$ & $\circ$ \\
        \cite{P23} & P, R & SM & $\bullet$ & $\bullet$ \\
        \cite{P533} & P, S & - & $\circ$ & $\circ$ \\
        \cite{P534} & - & - & $\bullet$ & $\circ$ \\
        \cite{P539} & P & BT & $\bullet$ & $\bullet$ \\
        \cite{P543} & - & - & $\bullet$ & $\circ$ \\
        \cite{P544} & P, R & $\circ$ & $\bullet$ & $\circ$ \\
        \cite{P555} & P & - & $\bullet$ & $\circ$ \\
        \cite{P564} & P & - & $\bullet$ & $\circ$ \\
        \cite{P566} & P, R & - & $\bullet$ & $\circ$ \\
        \cite{P569} & - & - & $\circ$ & $\circ$ \\
        \cite{P574} & P & - & $\bullet$ & $\circ$ \\
        \cite{P579} & P, R, S & SM & $\circ$ & $\circ$ \\
        \cite{P581} & P & - & $\circ$ & $\circ$ \\
        \cite{P589} & P & - & $\bullet$ & $\circ$ \\
        \cite{P593} & P & - & $\bullet$ & $\circ$ \\
        \cite{P598} & P, S & SM & $\circ$ & $\circ$ \\
        \cite{P619} & - & - & $\circ$ & $\circ$ \\
        \cite{P620} & P & SM & $\bullet$ & $\circ$ \\
        \cite{P622} & - & - & $\bullet$ & $\circ$ \\
        \cite{P623} & P, S & - & $\bullet$ & $\circ$ \\
        \bottomrule
    \end{tabular}
    \begin{tablenotes}
\item \emph{Abbreviations:} \textbf{P}: Parameter, \textbf{R}: Result, \textbf{S}: Status, \textbf{AD}: Activity Diagram, \textbf{SM}: State Machine, \textbf{BT}: Behavior Tree, \textbf{BPMN}: Business Process Model and Notation.\\
        \item \emph{Symbols:} $\bullet$ indicates the feature is supported; $\circ$ or - indicates the feature is absent or not supported.
    \end{tablenotes}
\end{minipage}
\end{table}

\autoref{tab:metamodel_comparison} compares the skill metamodels based on our clusters and characteristics, revealing trends in the literature. 
Regarding the skill interface, there is a strong consensus on the need for parameterization, with \lazyNumSubj{25}{76} out of 33 surveyed approaches supporting it.
However, explicit return results and status tracking are less universally adopted, appearing in \lazyNumSubj{15}{45} of the models \cite{P23, P535, P606}.

Concerning the description of behavior, there is a significant fragmentation. \lazyNumSubj{20}{61} of the proposed metamodels leave the internal behavioral control flow unspecified. Among those that do prescribe a formal behavior model, state machines are overwhelmingly the preferred paradigm \pctNum{24}, whereas behavior trees \pctNum{6} and activity diagrams \pctNum{3} remain marginal choices. The evaluation shows that no metamodel supports describing multiple behavior descriptions of a skill, hindering the compatibility machine tool and robotics descriptions.

Furthermore, the data shows a split in design philosophies regarding technology-agnosticism. Roughly half \pctNum{61} of the approaches intentionally abstract away from specific implementation details, aiming for broad interoperability, while the rest remain tied to specific technological stacks or middleware.

Finally, the evaluation of constraints exposes a critical research gap. The vast majority of the reviewed metamodels, \lazyNumSubj{26}{79} out of 33 metamodels, lack native support for defining execution constraints. Only a small subset fully integrates formal constraint mechanisms, indicating that precondition and postcondition validation is often delegated to external orchestration layers rather than being embedded within the skill metamodel itself.
 \section{The Unifying Metamodel}
\label{sec:Metamodel}
The unified metamodel is created by unification of the clustered classes as described in \autoref{subsec:metamodel_unification}. Consequently, the unified metamodel’s expressive power is restricted to the recurring constructs identified across the 33 source metamodels from the \sms.
Based on the unification, we define a skill as a technology-agnostic model of a machine function that can be interacted with via a parameterizable interface under certain constraints to follow a specific behavior. Each skill can be part of a skill composition or a skill hierarchy. Through the skill interface, skills can be used to build a higher-level plan. Using model-driven engineering \cite{HMR+19} the skill can be executed on the target platform.

\subsection{Overview}
\begin{figure}[t]
    \centering
    \begin{tikzpicture}

        \node[anchor=south west, inner sep=0] (image) at (0,0) {\includegraphics[width=0.6794\columnwidth]{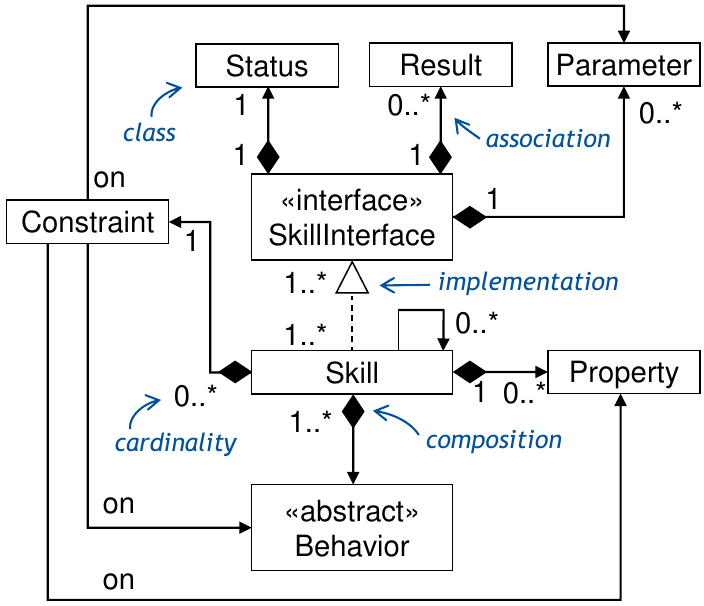}};
        
        \begin{scope}[x={(image.south east)}, y={(image.north west)}]

\end{scope}
    \end{tikzpicture}
    \caption{The center of the skill metamodel connected to the interface, constraints, behavior, and properties of the skill.}
    \label{fig:SkillCenter}
\end{figure}

\autoref{fig:SkillCenter} shows the center of our skill metamodel, which comprises constraints, properties, and an abstract \texttt{Behavior} that implements the \texttt{SkillInterface}. The \texttt{SkillInterface} takes \texttt{Parameter} as input and returns the \texttt{Status} and \texttt{Result} as output of a skill. The skill interface parameterizes the skill and provides information for skill-based planning. Based on the skill's return \textit{Status}, the plan can be monitored or dynamically updated. The \textit{Result} of a skill is relevant information for dynamic planning, as the outcome of a skill can affect plans. A \texttt{SkillInterface} can be implemented by multiple skills. A skill can be composed of any number of other skills, allowing a hierarchical structure in which skills can be atomic (primitive) or complex.

\begin{figure}[t]
    \centering
    \includegraphics[width=0.9265\columnwidth]{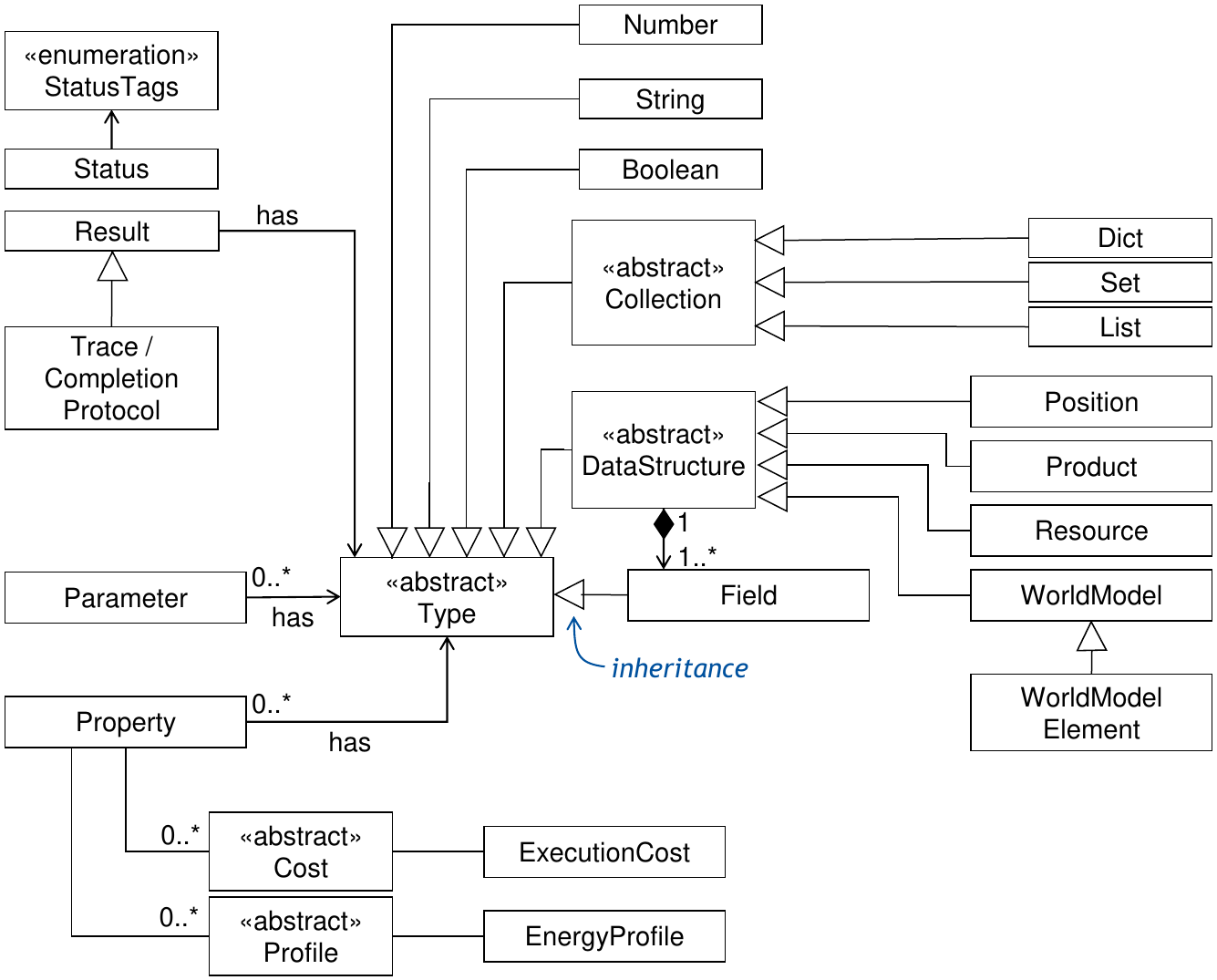}
    \caption{The part of the metamodel for specifying parameters, results, status, and properties of skills.}
    \label{fig:Parameter}
\end{figure}

\subsection{Parameter}
\autoref{fig:Parameter} shows the detailed metamodel of the classes \texttt{Parameter}, \texttt{Result}, \texttt{Status}, and \texttt{Property} and their relationships to another.  
In our metamodel, parameters can have an \texttt{Optionality}. 
This indicates whether the parameter is optional, has a default value, or is mandatory. 
In addition, a parameter must have a type. 
A type can be extended with different standard data types, like \texttt{String}, \texttt{Boolean}, and \texttt{Collection}, but also extended by custom-defined data structures that represent, \eg the \texttt{Product} that the skill can produce or the \texttt{Resource} the skill is executed on.  
The \texttt{Result} and \texttt{Property} also have a type. Specific kinds of properties are \texttt{Profiles} that represent a configuration of a skill, \eg for energy saving, \texttt{key performance indicators}, the \texttt{identification}, and \texttt{cost}. 
The \texttt{Status} indicates the execution status of a skill that is represented by an enum.

\subsection{Constraints}
\label{subsec:constraints}

 \begin{figure}[t]
    \centering
    \includegraphics[width=0.8853\columnwidth]{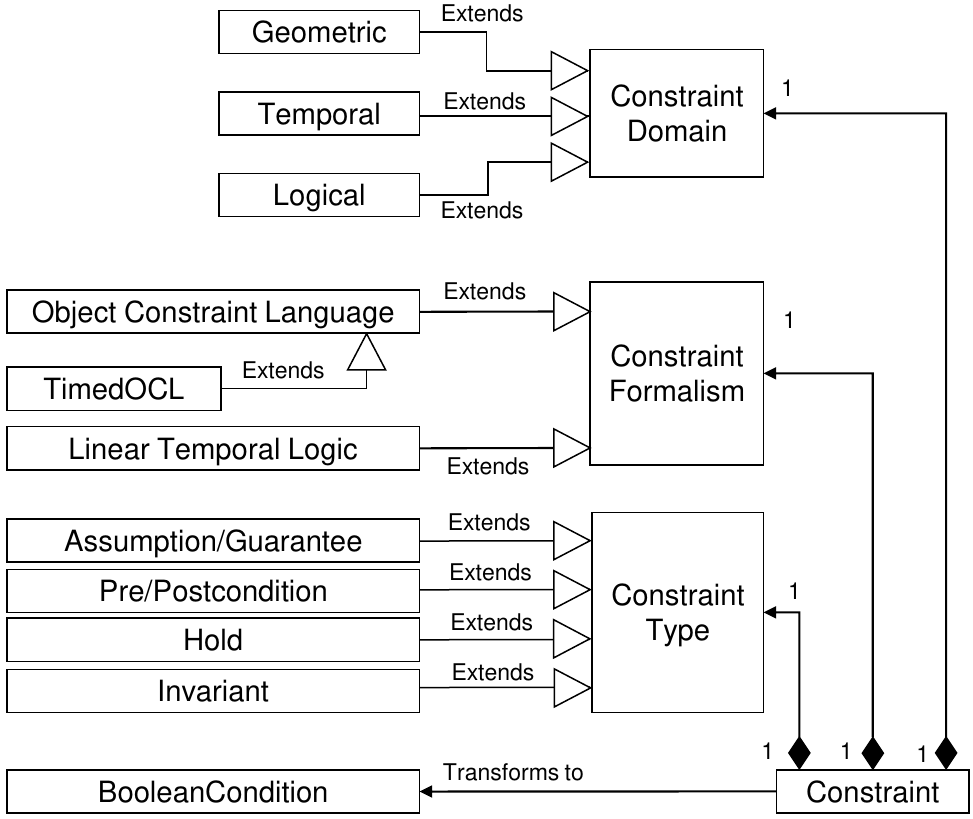}
    \caption{The part of the metamodel for specifying constraints for skills.}
    \label{fig:Constraints}
\end{figure}

Constraints in our metamodel restrict how, when, and where skills can be safely executed. 
\autoref{fig:Constraints} shows a detailed version of our constraint metamodel. 
A \texttt{Constraint} can have one \texttt{ConstraintDomain} that defines what is being constrained. We differentiate the following kinds of domains: 

\begin{inparaenum}[(1)]
    \item Geometric: Constraints related to physical space, kinematics, and boundaries,
    \item Temporal: Constraints related to time, durations, and sequences, or
    \item Logical: Constraints related to the states of machines, sensors, or data.
\end{inparaenum}

\begin{figure*}[t]
    \centering
    \includegraphics[width=0.82\textwidth]{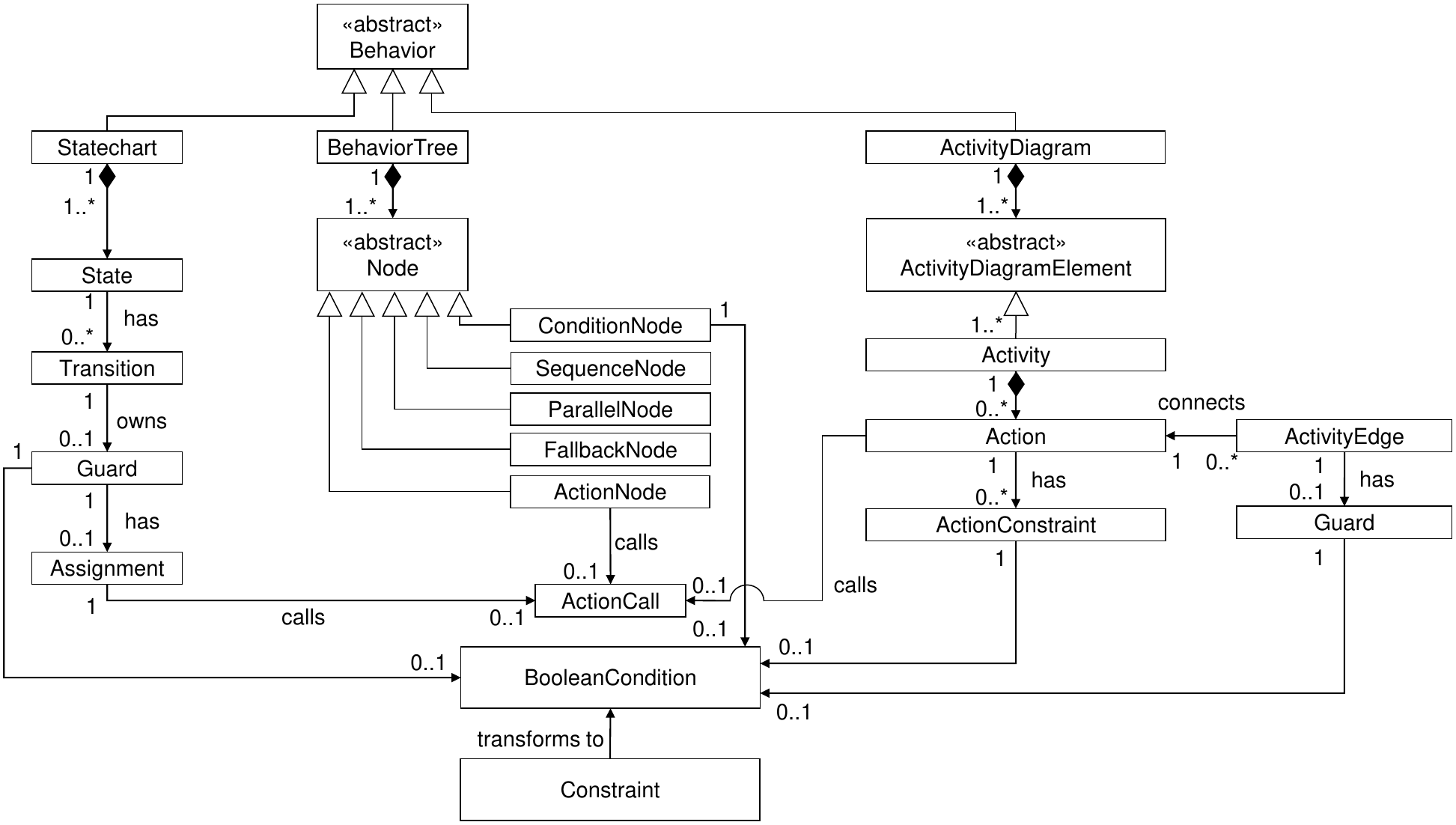}
    \caption{The part of the skill metamodel allowing for various kinds of behavior descriptions of a skill.}
    \label{fig:AU_MM_Behavior}
\end{figure*}

Additionally, a \texttt{Constraint} has a \texttt{Constraint\-Formalism} that states how the constraint is written.
In our case, the metamodel allows either \ocl or \ltl. \ocl is often used if the manufacturing systems are designed using \uml.
It allows engineers to write precise text-based rules about the system's states. TimedOCL extends \ocl to handle time-bounded or dynamic behavioral constraints.
\ltl in contrast, leverages mathematical logic that is used heavily in formal verification.
The \texttt{ConstraintType} states the kind of constructs that are used in the constraint definition. 
This branch defines the operational context of the constraint relative to the skill's lifecycle.
The \texttt{Assumption/Guarantee} is used for contract-based design between different manufacturing modules. A machine assumes it will receive a part within specific tolerances, and in return, it guarantees a processed part of a certain quality. 
\texttt{Pre/Postcondition} is often used by automated planners using the planning domain definition language. The precondition must be true before a skill starts \eg to execute ``Grasp'', the gripper must be empty, and the part must be present. 
The postcondition defines what becomes true after execution, \eg the gripper is full, and the part is grasped. An invariant is a rule that must hold true throughout the entire execution of a skill; \eg while executing a ``Transport Liquid'' skill, the container's orientation must remain upright at all times to prevent spills.
Finally, the hold condition must be maintained for a specific duration or specific phase, \eg a pneumatic press must hold a pressure of 50 bar for exactly 3 seconds to properly stamp the part.
To evaluate whether a constraint is fulfilled or not, we assume that it can always be transformed into a \texttt{Boolean} \texttt{Condition}. 

\subsection{Behavior}
The \texttt{Behavior} class specifies the behavior of each skill.
\autoref{fig:AU_MM_Behavior} shows the corresponding structure. A statechart, a behavior tree, an activity diagram, or a hybrid of these methods can define the behavior. Each behavior language serves different behavioral requirements of the skills.

\textbf{\textit{Statechart}} The first way to describe behavior in our metamodel is through states and transitions, represented as a statechart.
Each \texttt{Transition} has the option to own a \texttt{Guard}. A \texttt{Guard} is a boolean condition placed on the transition and results in a successful transition to the next state if it evaluates to true. In our metamodel, this \texttt{BooleanCondition} is defined by the \texttt{Constraints} of the skill as described in \autoref{subsec:constraints} and     \autoref{fig:Constraints}.
Each boolean condition maps to a constraint or a logical combination of constraints. Each \texttt{Guard} can have an \texttt{Assignment}, which is the action that is executed on a successful transition. The assignment results in the execution of an \texttt{Action} \texttt{Call} of the skill, which we describe in the following section. State machines of a skill have either a custom structure or a structure specified by a standard, e.g., the ProgramStateMachineType defined in the \opcua program specification part 10 \cite{OPCUAPart10} or the PackMLBaseStateMachineType defined in the \opcua specification derived from PackML \cite{OPCUAPackML}.

\textbf{\textit{Behavior Tree}} The second method for describing skills' behavior in our metamodel is through a \texttt{Behavior} \texttt{Tree}. Each behavior tree is composed of different kinds of nodes that specify the skill's behavior in each situation. Similar to statecharts, the behavior tree is connected to the \texttt{Constraints} of the metamodel (\autoref{fig:Constraints}). By matching each \texttt{ConditionNode} to a \texttt{BooleanCondition}  constraint, it can be reused in each behavior description. The \texttt{ActionNode} of the behavior tree is connected to the \texttt{ActionCall}, which realizes the execution of the action.

\textbf{\textit{Activity Diagram}} The third way of describing the skill behavior is through an \texttt{ActivityDiagram}. The activity diagram is described by \texttt{ActivityDiagramElements}. The \texttt{ActionConstraint} of an activity diagram is matched to the \texttt{BooleanCondition} resulting from a \texttt{Constraint} from the metamodel (\autoref{fig:Constraints}). The \texttt{Action} element of the activity diagram is connected to the \texttt{ActionCall} of the metamodel.
Every possibility of behavior description in our metamodel is connected to the constraint modeling for skills in our metamodel through the \texttt{BooleanCondition}.
Equally, every behavior description connects to the \texttt{ActionCall} of our metamodel. The action call guarantees an platform-specific realization of the action given by the behavior.

\subsection{Application-Specific Realization}
\begin{figure}[t]
    \centering
    \includegraphics[width=0.5147\columnwidth]{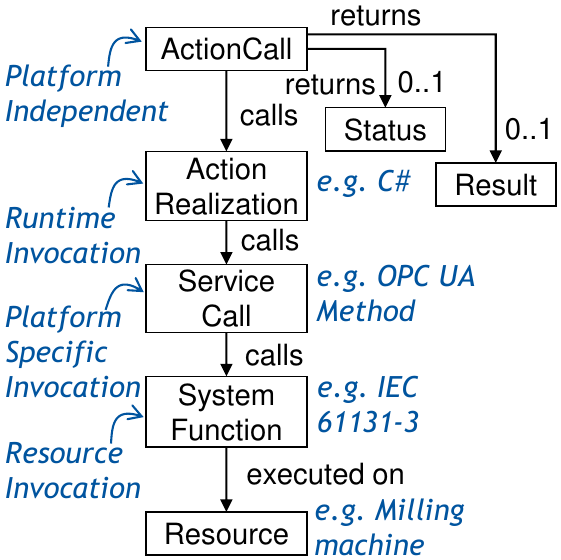}
    \caption{Layered execution of an action call of a skill.}
    \label{fig:AU_MM_ActionRealization}
\end{figure}

\autoref{fig:AU_MM_ActionRealization} shows the final part of our metamodel for realizing the actions in a skill. The behavior description of our skill model is connected to the platform- and application-specific realization of the skill via the \texttt{ActionCall} in \autoref{fig:AU_MM_Behavior}.
The element of the behavioral description executing the action element is connected to the \texttt{ActionCall}. The \texttt{ActionCall} is in the same modeling language as the behavior description.
Based on the concept of model-driven architecture for skills \cite{hossfeld2024universal}, this \texttt{ActionCall} is translated into a platform-independent \texttt{ActionRealization}. The \texttt{ActionRealization} is invoked during runtime. For the skill \textit{OpenClamp} one of the ActionRealization as part of the modeled state machine could be opening the valve to set the pressure of the clamp, \eg the function \texttt{private static boolean OpenValve()} in C\#.
The \texttt{ActionRealization} calls the platform-specific realization, \texttt{ServiceCall}, \eg an \opcua method called \texttt{OpenValve()}.
To execute the skill, a resource-specific implementation of the \texttt{SystemFunction} must be provided, \eg mapping the \opcua method to a snippet of executable code of a \plc. Using a Beckhoff \plc the system function corresponds to the function block \texttt{OpenValve()} with the implemented methods Start(), CheckState() and Abort().

 \section{Discussion}
\label{sec:Discussion}
\subsection{Comparison to Existing Metamodels}
\label{sec:ComparisonExistingMetamodels}
To demonstrate the value of the proposed unifying metamodel, we compare it against the three state-of-the-art models that showed the highest fulfillment across the identified modeling clusters in \autoref{tab:metamodel_comparison}.
The \CSS model \cite{P535} features an interface for parameter, result, and status definitions; describes behavior using state machines; remains technology-agnostic; and restricts capabilities through constraints.
Since the authors differentiate between a capability and a skill, they indirectly allow for a constraint definition on a skill by constraining the implementation-independent capability of a skill. The constraint definitions are limited to \OWL class expressions and do not allow for time-dependent constraint definitions. The behavior of the skill in the \CSS model is fixed to a state machine. In comparison, the unifying meta model allows for additional behavior modeling, \eg \bt or activity diagrams, following the strategy pattern. Additionally, the authors mainly mention \OWL and \opcua as implementation of capabilities and skills and neglect the \plc control language IEC 61131-3 as an implementation platform.
In SkiROS2 the authors present a skill-based robot control framework for \rostwo \cite{P3}. The skill model supports parameters, pre-, post-, and hold-conditions, and allows for a description in \bts. Unlike the unifying metamodel, it lacks support for state machines, a core requirement in discrete manufacturing.
In \cite{P616}, the authors model skills using an \opcua skill model and support hierarchical skill composition via a SkillType \opcua object. However, this model does not leverage existing behavior modeling techniques and remains technology- and platform-dependent due to its reliance on \opcua.

\subsection{Threats to Validity}
\label{sec:ThreatsToValidity}
The process of selecting the existing metamodels as part of our \sms and generating the unified metamodel, as well as the unifying metamodel itself, is subject to different kinds of threats of validity. In accordance with the taxonomy established by Wohlin et al. \cite{wohlin2012experimentation}, we evaluate these potential threats across four dimensions: construct validity, internal validity, external validity, and conclusion validity.

\textbf{Construct validity:} Since the unified metamodel is derived from the $33$ individual metamodels identified in the conducted \sms, its expressive capacity is confined to the constructs present within the majority of those constituent metamodels. 
There may be additional metamodels that were not in the scope of the \sms and therefore not part of the unification process.
To be as inclusive as possible, we did not restrict the search query to "skill" and "metamodel" but also included terms that describe similar concepts, \eg "capability", "representations" or "model" . Additionally, we performed snowballing in our \sms.
Any concepts not described as models in their publications, \eg only in implementations, are excluded from the proposed metamodel.

\textbf{Internal validity:} Focuses on whether errors were made while collecting data from the \sms and constructing the unifying metamodel. The main risk was that different original authors used varying terminology and levels of detail to describe skills, leading to potential misinterpretation. To minimize this bias, multiple researchers independently analyzed and discussed the clustering of concepts before agreeing on the final metamodel structure.

\textbf{Conclusion validity:}
For reproducing the \sms and the generation process of the unified metamodel we have detailed the complete research method in the replication package.

\textbf{External Validity:} The unifying metamodel enhances system compatibility by standardizing skill interfaces to support diverse parameter types for \ppr framework integration. The high-expressiveness constraint languages preserve condition logic while supporting multiple behavior descriptions rather than relying on a single approach like existing literature. Limitations arise primarily from dynamic features in specific domain models (\eg continuous evaluation or prediction) and paradigm-inherent traits like ontology transitivity. The unified metamodel balances generalization and complexity through its modular design. By supporting profile-based implementation, it remains scalable. Engineers can use a streamlined version for simple sensors or the full framework for complex manipulators, ensuring consistent logic across all applications.

\section{Conclusion}
\label{sec:Conclusion}

Based on our \sms, we identify publications that describe a skill metamodel in skill-based manufacturing. 
We cluster the classes in the metamodel according to the syntactic and semantic similarities described by the authors. 
Analyzing the clustered metamodels, we derive a unifying metamodel comprising a technology-agnostic model that, if the defined constraints are fulfilled, can be interacted with via a parameterizable interface to exhibit a specific behavior. To bridge the gap between manufacturing and robotics definitions, the unifying metamodel uses state machines, \bts, or activity diagrams to provide an abstract representation of skill behavior. Using the unified metamodel, practitioners can describe skills across multiple domains and apply them to production planning. The orchestration of multiple skills based on the unifying metamodel remains a topic for future work, \eg in form of a domain-specific language.

\section*{Acknowledgment}
This research was funded by the Ministry of Science, Research and Arts of the State of Baden-Württemberg through the InnovationsCampus Future Mobility (ICM), specifically within the projects AutoUniManu and ARISE.

\balance

\typeout{get arXiv to do 4 passes: Label(s) may have changed. Rerun}
\end{document}